\documentclass[conference,10pt]{IEEEtran}
\usepackage[T1]{fontenc}
\usepackage{amsmath,amssymb}
\usepackage{graphicx,booktabs,array}
\usepackage[caption=false,font=footnotesize]{subfig}
\usepackage{xcolor}
\usepackage{tikz}
\usetikzlibrary{arrows.meta,positioning,fit,backgrounds}
\usepackage[hidelinks]{hyperref}
\hypersetup{pdfauthor={},pdftitle={OmniCXL: Streaming Multimodal Inference over a CXL Memory Pool},pdfsubject={CXL shared-memory communication for multimodal inference},pdfkeywords={CXL, multimodal inference, shared memory}}
\newcommand{\sys}{OmniCXL}

\begin{document}
\title{Streaming Speech Generation over CXL Shared Memory}
\author{\IEEEauthorblockN{Mujahid Al Rafi\IEEEauthorrefmark{1}, Lihan Hu\IEEEauthorrefmark{2}, Younghoon Min\IEEEauthorrefmark{1}, Jongryool Kim\IEEEauthorrefmark{1}}
\IEEEauthorblockA{\IEEEauthorrefmark{1}SK hynix, San Jose, CA, USA\\
\IEEEauthorrefmark{2}University of Iowa, Iowa City, IA, USA}}
\maketitle
\begin{abstract}
Streaming speech generation on separate hosts requires model stages to exchange intermediate data throughout each request. Our trace-driven experiment shows that initialization objects account for only 2.39\% of transfers from the reasoning stage to the audio-code generation stage, yet carry 88.18\% of the bytes on that path. We present OmniCXL, a shared-memory transport that uses a Compute Express Link (CXL) memory pool to carry both large initialization objects and small streaming chunks. Consumers locate chunks by request, and producers reclaim each buffer as soon as its consumer acknowledges it. Separate producer and consumer generation counters support reuse without cross-host atomic read--modify--write operations. Provisioning 16~KiB and 4~MiB buffers reduces the capacity reserved for payloads by 94.6\% relative to provisioning the same number of uniformly sized 4~MiB buffers. We evaluate OmniCXL on three NVIDIA H200 hosts running the vLLM-Omni speech pipeline. With 60 requests in flight, mean time to first audio and mean end-to-end latency fell by 37.6\% and 42.8\%, respectively, when OmniCXL replaced vLLM-Omni's default Mooncake RDMA transport. Under the same load, OmniCXL completed 98.8\% more requests per second. These results show that matching buffer sizes to the observed payload distribution can reduce reserved memory while a shared CXL pool supports low-latency streaming across hosts.

\end{abstract}


\section{Introduction}
\begin{figure*}[!t]
\centering
\resizebox{0.98\textwidth}{!}{%
\begin{tikzpicture}[
    >=Latex, font=\footnotesize,
    engine/.style={draw=blue!65!black, fill=blue!7, rounded corners=2pt,
                   align=center, minimum width=26mm, minimum height=14mm},
    endpoint/.style={draw=black!45, fill=black!3, rounded corners=2pt,
                     align=center, minimum width=21mm, minimum height=12mm},
    transport/.style={draw=teal!75!black, fill=teal!8, rounded corners=2pt,
                      align=center, minimum width=35mm, minimum height=11mm},
    lab/.style={font=\scriptsize, text=black!75, align=center},
    route/.style={-Latex, thick, teal!70!black},
    host/.style={draw=blue!55!black, dashed, rounded corners=3pt,
                  fill=blue!2, inner xsep=7mm, inner ysep=5mm}
]
\node[endpoint] (in) at (0,0) {Client\\request};
\node[engine] (think) at (3.1,0) {\textbf{Thinker}\\reasoning / states};
\node[engine] (talk) at (8.1,0) {\textbf{Talker}\\audio-code generation};
\node[engine] (wav) at (13.1,0) {\textbf{Code2Wav}\\waveform synthesis};
\node[endpoint] (out) at (16.35,0) {Streaming\\audio response};
\begin{scope}[on background layer]
\node[host,fit=(think)] (host1) {};
\node[host,fit=(talk)] (host2) {};
\node[host,fit=(wav)] (host3) {};
\end{scope}
\node[lab] at (3.1,0.99) {\textbf{Host 1} (H200)};
\node[lab] at (8.1,0.99) {\textbf{Host 2} (H200)};
\node[lab] at (13.1,0.99) {\textbf{Host 3} (H200)};
\draw[-Latex, thick] (in)--node[above,lab]{prompt} (think);
\draw[-Latex, thick] (wav)--node[above,lab]{audio chunks} (out);
\node[transport] (r1) at (5.6,-1.85) {\textbf{OmniCXL route 1}\\4\,MiB / 16\,KiB cells};
\node[transport] (r2) at (10.6,-1.85) {\textbf{OmniCXL route 2}\\16\,KiB cells};
\draw[route] (think.south east) -- node[lab,above,sloped]{publish} (r1.north west);
\draw[route] (r1.north east) -- node[lab,above,sloped]{retrieve by key} (talk.south west);
\draw[route] (talk.south east) -- node[lab,above,sloped]{publish} (r2.north west);
\draw[route] (r2.north east) -- node[lab,above,sloped]{retrieve by key} (wav.south west);
\node[lab,below=2mm of r1] {Intermediate states / embeddings};
\node[lab,below=2mm of r2] {Audio-code chunks};
\node[lab,anchor=west,text=teal!70!black] at (-1.05,-1.85) {\textbf{CXL payload transfer}};
\end{tikzpicture}%
}
\caption{Three-host speech-serving deployment of OmniCXL. Thinker, Talker, and Code2Wav execute on separate hosts, each with an NVIDIA H200 GPU. Shared CXL-memory routes transfer intermediate states and audio-code chunks across the two host boundaries; cell sizes reflect the evaluated configuration.}
\label{fig:omni_overview}
\end{figure*}
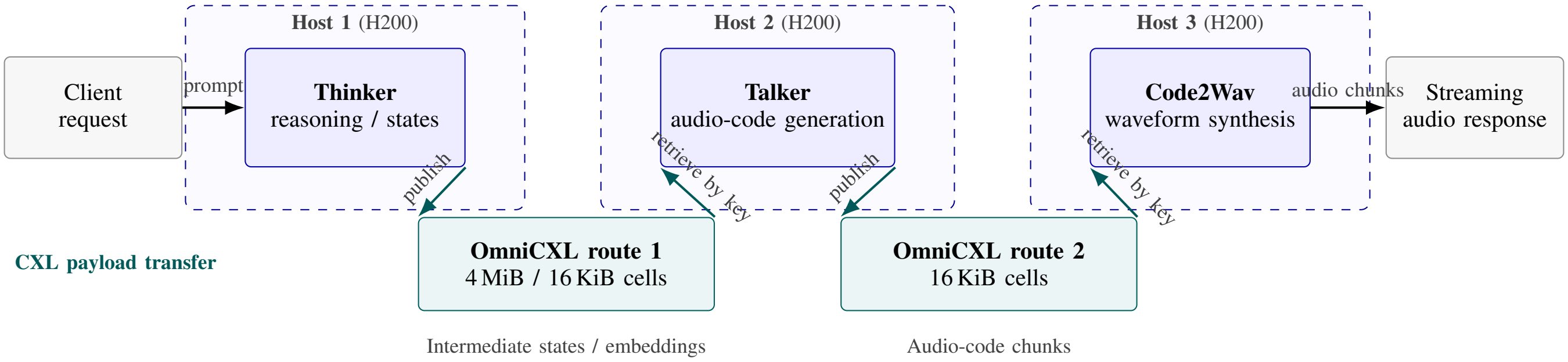

Multimodal generation increasingly decomposes inference across specialized model stages. In speech generation, the Thinker produces linguistic and latent representations, the Talker converts them into audio codes, and Code2Wav synthesizes waveform segments~\cite{omni,qwen}. Disaggregated execution allows these stages to be scheduled and provisioned independently, but makes intermediate data exchange part of the response path. Unlike one-time model-state transfers, intermediate payloads are exchanged throughout streaming generation, making transport efficiency relevant to both initial response latency and sustained delivery. Concurrent requests further amplify this requirement, as communication must overlap with independently scheduled execution rather than serialize progress across stages. Our deployment places Thinker, Talker, and Code2Wav on three separate NVIDIA H200-equipped hosts, connected through two shared CXL-memory routes (Fig.~\ref{fig:omni_overview})~\cite{omni_report}.

This communication pattern differs fundamentally from the KV-cache transfers of prefill--decode disaggregation~\cite{distserve,splitwise}. Multimodal stages exchange short-lived objects associated with individual requests and chunk sequences. Because requests progress independently, the consumer may retrieve chunks in a different order from their cross-request publication order. Efficient serving therefore requires more than fast byte movement: a transport must provide request-keyed discovery, bounded buffering, and timely reclamation of each consumed object. Shared CXL memory exposes a common storage region, yet its effective use depends on the software protocol that manages ownership and visibility~\cite{cxl31,cxlsync}.

A second challenge is the coexistence of large initialization transfers and frequent small streaming chunks. The exact distribution depends on the vLLM-Omni model, serialization, and chunking configuration~\cite{omni_report}. We capture 14,949 transfers from 300 speech requests and find a pronounced asymmetry: 12,270 recurring Thinker chunks contain 4,273 bytes each, whereas only 300 initialization chunks account for 88.18\% of that route's transferred bytes. The largest initialization object exceeds 3.3\,MiB. A uniform pool sized for this tail would allocate large cells to thousands of small transfers; a pool composed only of small cells would not represent the observed size range. This motivates a transport that adapts its \emph{buffer geometry} to the workload while keeping its \emph{ownership protocol} independent of payload size.

We introduce \sys{}, a CXL shared-memory transport designed around these two requirements. First, \emph{trace-informed size classes} accommodate initialization and streaming objects with 4\,MiB and 16\,KiB cells, respectively. Second, \emph{route-specialized ownership} separates producer-written publication state from consumer-written acknowledgement state. This enables per-cell reuse without cross-host atomic read--modify--write operations, while private request-key indices support out-of-order retrieval across concurrent streams. The protocol couples the ownership handshake to explicit payload-visibility ordering, preserving safe reuse over CXL shared memory.

Our contributions are threefold: (i) a characterization of configuration-dependent inter-stage payloads and their implications for shared-memory capacity; (ii) the design and implementation of a request-keyed, generation-based transport with independently reclaimable, size-classed cells; and (iii) a three-host H200 evaluation against Mooncake RDMA and DRAM. The size-class geometry reduces provisioned cell capacity from 20,480 to 1,100\,MiB (94.63\%), and at concurrency 60 OmniCXL improves request throughput by 98.8\% while reducing mean first-audio and end-to-end latency by 37.6\% and 42.8\%, respectively, relative to default Mooncake RDMA.

\section{Background and Communication Requirements}
\subsection{Communication in staged inference}
Existing LLM-serving systems primarily optimize execution scheduling and KV-cache management. Orca and vLLM establish iteration-level scheduling and paged KV storage~\cite{orca,vllm}; Sarathi-Serve, Llumnix, NanoFlow, FastServe, and AlpaServe improve scheduling, multiplexing, migration, and execution overlap~\cite{sarathi,llumnix,nanoflow,fastserve,alpaserve}. Other serving systems address predictable execution, heterogeneous placement, and accelerator-memory budgets~\cite{clockwork,helix,flexgen,slora}. DistServe, Splitwise, and Mooncake further decouple prefill and decoding or manage shared KV state~\cite{distserve,splitwise,mooncake}. Multimodal systems introduce additional heterogeneous generators and recurrent stage boundaries~\cite{qwen25,omni_report,sglang}. In the Qwen3-Omni speech route, the Thinker, Talker, and Code2Wav stages exchange transient intermediate objects rather than persistent KV-cache blocks~\cite{qwen}.

\begin{figure*}[!t]
\centering
\resizebox{.93\textwidth}{!}{%
\begin{tikzpicture}[font=\footnotesize,>=Latex,
 chip/.style={draw=black!45,rounded corners=1.5pt,minimum width=19mm,minimum height=7mm,align=center},
 small/.style={font=\scriptsize,align=left}]
\node[anchor=east] at (1.6,0) {Published:};
\node[anchor=east] at (1.6,-0.84) {Retrieved by key:};
\foreach \name/\idx/\color in {A_0/0/blue!13,B_0/1/orange!20,A_1/2/blue!13,C_0/3/green!17} {
  \node[chip,fill=\color] at (2.7+2.40*\idx,0) {$\mathrm{\name}$};
}
\foreach \name/\idx/\color in {B_0/0/orange!20,A_0/1/blue!13,C_0/2/green!17,A_1/3/blue!13} {
  \node[chip,fill=\color] at (2.7+2.40*\idx,-0.84) {$\mathrm{\name}$};
}
\node[small,anchor=west] at (12.4,0) {Producer's order};
\node[small,anchor=west] at (12.4,-0.84) {Consumer's key requests};
\end{tikzpicture}%
}
\caption{Interleaved publication and request-keyed consumption across independent streams. Retrieval order may differ across requests, while ordering constraints within each stream are enforced by the serving runtime.}
\label{fig:pipeline}
\end{figure*}
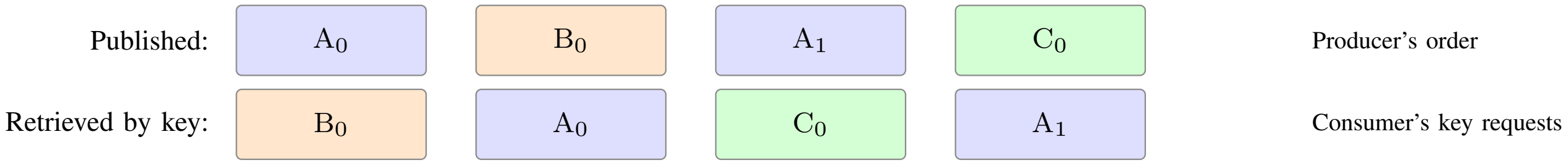

These stage boundaries require \emph{request-keyed retrieval}: each transfer is associated with a request, producing stage, and chunk sequence number. Since stage execution is independently scheduled, the order in which downstream consumers request chunks need not match the order of publication across requests (Fig.~\ref{fig:pipeline}). Buffer reclamation must likewise be tied to the consumption of an individual chunk, without imposing a global FIFO drain. An indexed queue could provide keyed delivery; OmniCXL's contribution is to combine that semantic requirement with an ownership protocol and allocation scheme tailored to CXL shared memory.

\subsection{CXL shared-memory semantics}
CXL memory sharing supplies the common data region; OmniCXL supplies the ownership and visibility discipline for its use. Publication becomes visible only after the producer completes its payload writes, and acknowledgement follows consumer-side data acquisition~\cite{cxlsync}. Prior studies describe memory-sharing architectures and synchronization across CXL hosts~\cite{cxlsharing,megalon,ctxnl}. Our target platform maps the same physical CXL region into both endpoints and provides aligned status-word access together with explicit cache-management and fencing operations. OmniCXL uses these properties to order payload transfer and metadata transitions across hosts.

Each route has one producer process and one consumer process, with local synchronization across threads. This fixed ownership of metadata writers is a useful consequence of the staged serving topology: publication and acknowledgement never contend to modify the same shared status word. Cells remain immutable during outstanding transfers and become reusable upon their own acknowledgement, regardless of the state of other requests.

\section{Trace-Informed Transport Design}
\subsection{Route-specialized ownership}
\begin{figure}[!t]
\centering
\begin{tikzpicture}[font=\footnotesize,>=Latex,node distance=4mm,
 box/.style={draw,rounded corners,align=center,minimum width=32mm,minimum height=9mm}]
\node[box,fill=blue!8] (p) {Producer stage\\serialize payload};
\node[box,fill=green!8,right=7mm of p] (c) {Consumer stage\\deserialize payload};
\node[box,fill=orange!10,below=7mm of p] (pool) {Shared CXL cells\\header + payload};
\node[box,fill=purple!8,below=7mm of c] (maps) {Publication / ack maps\\one writer per map};
\draw[->] (p)--node[left]{write}(pool);
\draw[->] (pool.east)--(c.south west);
\draw[->] (p.south east)--(maps.north west);
\draw[->] (c)--node[right]{acknowledge}(maps);
\end{tikzpicture}
\caption{OmniCXL's ownership-specialized transport. Cell data and single-writer publication/acknowledgement maps reside in shared CXL memory; key indices and cached peer state remain private to each endpoint.}
\label{fig:arch}
\end{figure}
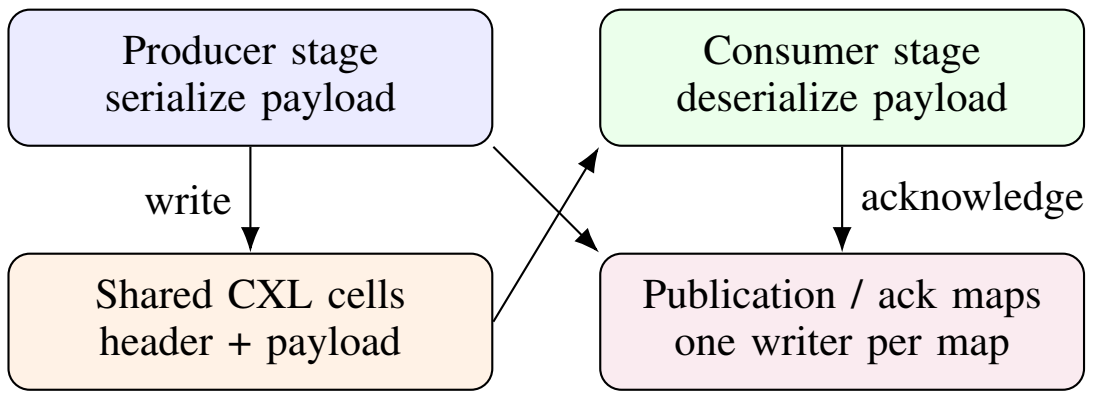

OmniCXL specializes communication to the producer--consumer relationships between neighboring stages (Fig.~\ref{fig:arch}). A route contains reusable cells, a producer-owned publication map, and a consumer-owned acknowledgement map. The producer writes an object and publishes its generation; the consumer discovers it by request key and acknowledges the cell after copying the payload. Unlike a globally ordered message queue, the resulting transfer path allows concurrent requests to advance and release buffer capacity independently. Ownership metadata is compact, each shared status map has a single writer, and request-key indexing remains private to the consumer. A finite pool provides natural credit-based backpressure without discarding chunks.

\subsection{Payload-size asymmetry}
\begin{figure*}[!t]
\centering
\includegraphics[width=.98\textwidth]{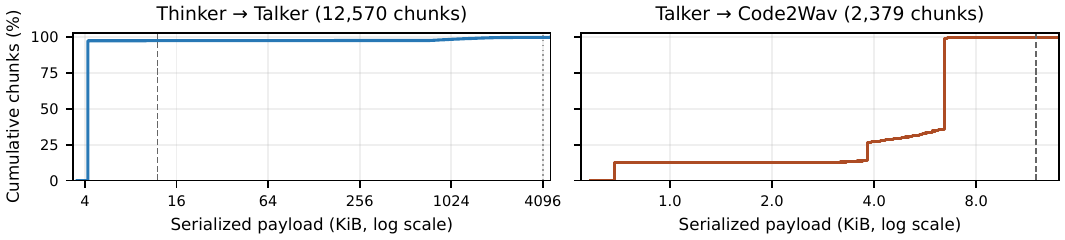}
\caption{Payload-size CDF for the evaluated 300-request configuration; successful PUTs counted once, with matching GETs. Sizes exclude the 4\,KiB header. Dashed: small-cell payload limit (12\,KiB); dotted: large-cell limit (4,092\,KiB).}
\label{fig:payload_cdf}
\end{figure*}

\begin{figure*}[!t]
\centering
\includegraphics[width=.98\textwidth]{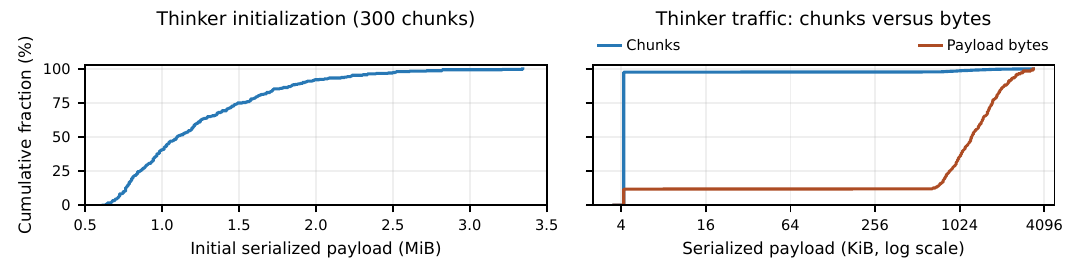}
\caption{Thinker initialization sizes (left) and chunk-weighted versus byte-weighted CDFs (right) for the measured configuration. Initial chunks are 2.39\% of messages but 88.18\% of payload bytes.}
\label{fig:payload_tail}
\end{figure*}

We characterize the payloads produced by 300 LibriSpeech-based speech requests~\cite{librispeech} under one vLLM-Omni deployment configuration. The trace contains 14,949 transfers across two stage boundaries, with matching publication and retrieval records. Figures~\ref{fig:payload_cdf} and~\ref{fig:payload_tail} report serialized payload sizes, excluding the 4\,KiB transport header. These distributions reflect the configured streaming granularity and model representations~\cite{omni_report}.

The Thinker--Talker route contributes 12,570 chunks. Its 300 initialization objects range from 660,467 to 3,506,563 bytes, whereas all 12,270 subsequent chunks contain 4,273 bytes. Although initialization represents only 2.39\% of its chunks, it accounts for 88.18\% of transferred bytes. The Talker--Code2Wav route contributes 2,379 smaller chunks, with a maximum of 6,719 bytes. The contrast between chunk-weighted and byte-weighted distributions establishes the central provisioning insight: small objects dominate message frequency, while comparatively rare large objects dominate byte volume. Separating these regimes into cell classes preserves the full observed payload range without reserving large buffers for every streaming chunk.


With a 4\,KiB header, 16\,KiB cells accommodate 97.61\% of Thinker transfers and all measured audio-code transfers, but none of the initial Thinker objects. A 2\,MiB class would still exclude 24 observed Thinker payloads. Because the connector does not fragment objects, a capacity selected only from the p99 (1,267,415 bytes) would fail on larger observed transfers. Table~\ref{tab:coverage} summarizes this tradeoff and motivates separate small and large classes. These observations establish a complete sizing target for the evaluated configuration and a trace-guided method for selecting classes under other configurations.

\begin{table}[!t]
\caption{Observed cell-size coverage for the measured configuration, including the 4\,KiB transport header.}
\label{tab:coverage}
\centering\footnotesize
\begin{tabular}{lrr}
\toprule
Cell capacity & Thinker chunks fitting & Audio chunks fitting \\
\midrule
8\,KiB & 0 / 12,570 & 642 / 2,379 \\
16\,KiB & 12,270 / 12,570 & 2,379 / 2,379 \\
1\,MiB & 12,391 / 12,570 & 2,379 / 2,379 \\
2\,MiB & 12,546 / 12,570 & 2,379 / 2,379 \\
4\,MiB & 12,570 / 12,570 & 2,379 / 2,379 \\
\bottomrule
\end{tabular}
\end{table}

\subsection{Size-class provisioning}
The evaluated configuration uses 4\,MiB cells for large Thinker outputs and 16\,KiB cells for smaller Thinker and audio-code payloads (Table~\ref{tab:pools}). With a 4\,KiB header, 16\,KiB cells provide 12\,KiB of encoded payload capacity, covering every recurring chunk in the trace; 4\,MiB cells cover all observed initialization objects. Class selection is determined by encoded size rather than stage identity or chunk position. The same publication, retrieval, and acknowledgement protocol operates across both classes, so alternate vLLM-Omni configurations can retain the protocol while selecting cell capacities and credit budgets appropriate to their chunk-size distribution. Oversized objects are detected explicitly, allowing class geometry to be provisioned for the target workload.

\begin{table}[!t]
\caption{Size classes in the evaluated configuration; capacities include the transport header.}
\label{tab:pools}
\centering\footnotesize
\begin{tabular}{llrr}
\toprule
Route & Class & Cells & Encoded size \\
\midrule
Thinker--Talker & Large & 256 & 4\,MiB \\
Thinker--Talker & Small & 3,840 & 16\,KiB \\
Talker--Code2Wav & Small & 1,024 & 16\,KiB \\
\bottomrule
\end{tabular}
\end{table}

\subsection{Keyed discovery and cell reclamation}
A producer acquires a free credit from the appropriate size class, writes the encoded object, completes the required visibility operations, and publishes its generation. Local producer threads coordinate allocation, while credit exhaustion applies bounded backpressure without holding the allocation lock. This decouples transient capacity pressure from the ownership of already published objects.

The consumer builds a private request-key index from discovered publications. Batched discovery amortizes status-map refreshes across waiting requests, and cached entries provide direct lookup for already discovered objects. The consumer verifies object identity, acquires its payload, and acknowledges that cell independently of other requests. Because acknowledgement follows successful byte transfer rather than global queue progress, a slow request does not prevent reclaimed credits from other requests from returning to the producer.

\subsection{Data movement and memory footprint}
OmniCXL integrates serialization with a native shared-memory copy path. Direct access to serialized sources, reusable receive buffers, and cache-line-aligned parallel partitions reduce host-side copy overhead; cached and non-temporal variants are paired with the required visibility operations. These techniques complement the ownership protocol by keeping data movement efficient across both small and large payload classes.

The configured 5,120 cells reserve 1,100\,MiB for encoded objects, plus approximately 320\,KiB of per-cell control storage and 2\,KiB of status maps. The full mapping occupies 1,102\,MiB including alignment and layout metadata. An equal-count pool of uniform 4\,MiB cells would reserve 20,480\,MiB for encoded objects; size classes therefore reduce provisioned cell capacity by \textbf{94.63\%}, or \textbf{18.6$\times$}.

We quantify per-transfer allocation efficiency as
\begin{equation}
U=\frac{\sum_j S_j}{\sum_j C(j)},
\end{equation}
where $S_j$ is the serialized payload size and $C(j)$ is the selected cell capacity. The trace achieves \textbf{30.45\%} payload utilization with size classes, versus \textbf{0.728\%} for uniform 4\,MiB cells under this metric. Together, these measurements show how separating common streaming chunks from large initialization objects improves the efficiency of a bounded shared-memory pool.

\begin{figure*}[!t]
\centering
\subfloat[Time to first audio.\label{fig:serving_ttfa}]{\includegraphics[width=.485\textwidth]{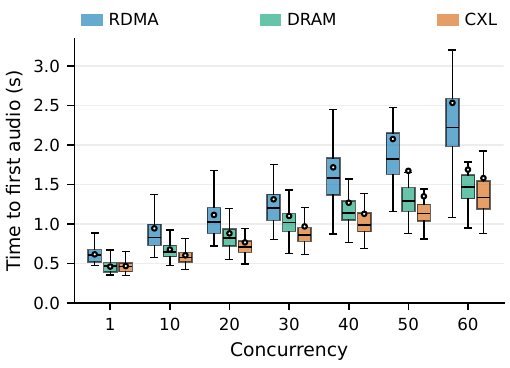}}
\hfill
\subfloat[Throughput and goodput.\label{fig:serving_throughput}]{\includegraphics[width=.485\textwidth]{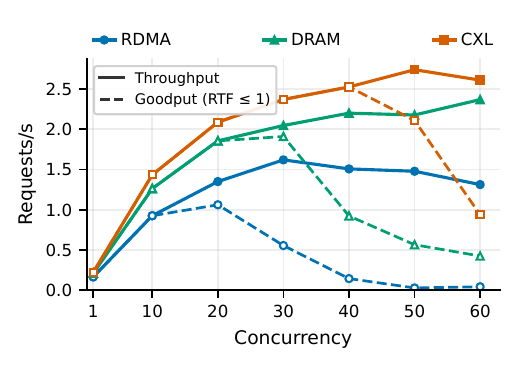}}\\[1mm]
\subfloat[End-to-end request latency.\label{fig:serving_e2e}]{\includegraphics[width=.485\textwidth]{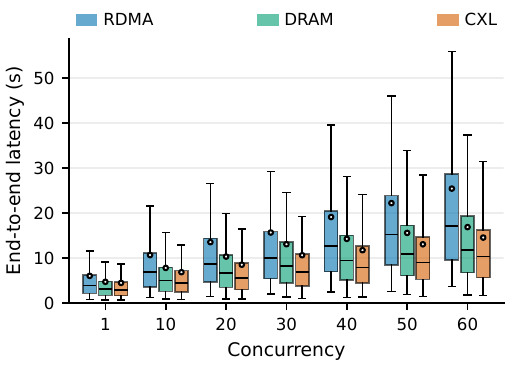}}
\hfill
\subfloat[Real-time factor (RTF).\label{fig:serving_rtf}]{\includegraphics[width=.485\textwidth]{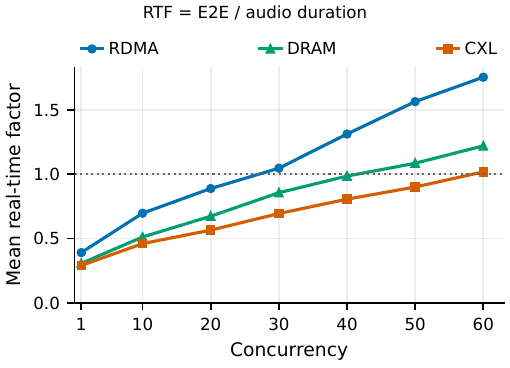}}
\caption{Speech-serving comparison of default Mooncake RDMA, DRAM, and variable-slot CXL across seven concurrency settings (300 requests per configuration). Latency boxes show quartiles, black median lines, and white mean markers; whiskers use 1.5-IQR limits and outliers are omitted. Throughput is successful requests divided by run wall time. These are within-run distributions, not confidence intervals. Panel (b) overlays throughput (solid) and goodput (dashed), counting requests with individual RTF $\leq1$. Panel (d) reports mean per-request RTF, defined as end-to-end latency divided by generated-audio duration; lower is better.}
\label{fig:results}
\end{figure*}

\section{Generation-Based Ownership and Visibility}
\subsection{Single-writer generation protocol}
Each cell $i$ has a publication bit $P_i$, written exclusively by the producer, and an acknowledgement bit $A_i$, written exclusively by the consumer. Both bits are initialized to zero. Cell availability is determined by
\begin{equation}
\mathrm{ready}(i)=P_i\oplus A_i,\qquad
\mathrm{free}(i)=\neg\mathrm{ready}(i).
\end{equation}
After obtaining a free cell, the producer writes the payload and publishes it by toggling $P_i$ only after completing the required visibility operations. The consumer reads the published generation, validates and copies its payload, and sets $A_i$ to the generation it consumed. Metadata words are maintained in writer-local shadows and published through aligned stores; local mutexes serialize threads within an endpoint. The protocol therefore avoids cross-host atomic read--modify--write operations.

A one-bit generation is sufficient under exclusive, stable endpoint ownership. Each publication consumes a credit that cannot be restored until the matching acknowledgement; consequently, the producer cannot cycle through another publication while the previous generation remains outstanding. A stale observation can delay credit recovery but cannot authorize premature overwrite. This safety property requires ordered payload visibility and generation-specific acknowledgements, not simply atomicity of an individual status store.

For the encoded cell contents $D_i$, the required ordering is
\begin{equation}
\begin{gathered}
\mathrm{write}(D_i)\prec\mathrm{publish}(P_i)\prec\mathrm{read}(D_i),\\
\mathrm{read}(D_i)\prec\mathrm{ack}(A_i)\prec\mathrm{overwrite}(D_i).
\end{gathered}
\end{equation}
The implementation enforces these dependencies with payload completion, invalidation, and fencing operations appropriate to the target CXL memory device. Under the assumed cross-host memory visibility guarantees, the generation-based handshake ensures that a cell cannot be reused until its previously published payload has been consumed and acknowledged.

\subsection{Compact metadata and cached observations}
Each endpoint owns one status map per route. The two 4,096-bit publication maps and two acknowledgement maps occupy 2\,KiB in total; the audio route uses only 1,024 of its reserved bits. With 64-byte cache lines, a remote 512-byte map spans eight lines. A consumer that retains its locally written acknowledgement state can discover publications by refreshing only the remote map, reducing full-scan invalidations from 16 lines for both maps to eight for the publication map. These counts describe software cache-management operations, not measured fabric traffic.

The connector also caches peer state conservatively: previously observed free credits or outstanding publications remain usable until the next ownership transition, while uncertain state triggers a remote refresh. This limits redundant metadata discovery without weakening the rule that each new publication requires a distinct acknowledged credit. Payload cache maintenance and status-ordering fences remain necessary regardless of metadata caching.

\subsection{Session consistency}
A shared layout descriptor records the protocol version, mapping extent, and size-class geometry. Endpoints attach to the same session configuration, and initialization occurs between sessions after outstanding ownership has been quiesced. Transient delivery is completed when the consumer has copied and acknowledged the serialized object; application deserialization then proceeds independently. This session discipline keeps generation reuse and buffer ownership well-defined across repeated serving deployments.

\section{Evaluation}
\subsection{Experimental methodology}
We evaluate the Thinker, Talker, and Code2Wav speech pipeline on three hosts, each with an NVIDIA H200 GPU (141\,GB HBM), 256\,GB local DRAM, and a 100\,Gbps Mellanox MT4123 NIC. The hosts share a Niagara 2.0 CXL Type-3 memory pool, characterized in our setup by 640\,ns access latency and 10.1\,GB/s bandwidth. We compare the default vLLM-Omni Mooncake Transfer Engine RDMA path~\cite{omni}, a DRAM configuration, and OmniCXL with the size classes in Table~\ref{tab:pools} and the optimized ownership, discovery, and copy path. In the DRAM configuration, all three model stages are in the same host sharing POSIX shared memory.

Our LibriSpeech-based benchmark~\cite{librispeech} spans concurrency 1, 10, 20, 30, 40, 50, and 60. Each transport--concurrency setting processes the same 300 request inputs under matching client generation settings. Across 21 runs, all 6,300 requests complete successfully. Concurrency denotes the maximum number of client requests admitted simultaneously. Time to first audio (TTFA) is measured from API invocation to the first nonempty audio chunk; end-to-end latency ends at request completion. Throughput is successful requests divided by benchmark wall time. We report per-request latency distributions and run-level throughput in Fig.~\ref{fig:results}.

\subsection{Latency and throughput improvements}
Across every tested concurrency, OmniCXL delivers higher throughput and lower mean TTFA and end-to-end latency than the default Mooncake RDMA path (Figs.~\ref{fig:serving_ttfa}--\ref{fig:serving_e2e}). At concurrency 60, it sustains \textbf{2.608 requests/s}, versus \textbf{1.312 requests/s} for RDMA: a \textbf{98.8\% throughput increase}. Mean TTFA declines from 2.532 to 1.580\,s (\textbf{37.6\%}), while mean end-to-end latency falls from 25.411 to 14.529\,s (\textbf{42.8\%}). This simultaneous improvement in completion rate and response latency highlights the value of a communication path tailored to streaming stage boundaries.

At concurrency 40, OmniCXL reaches \textbf{2.523 requests/s} versus 1.507 for RDMA and 2.198 for DRAM. Across tested settings, it improves throughput by \textbf{35.0\%--98.8\%} and mean TTFA by \textbf{24.1\%--37.6\%} over RDMA. 

\noindent\textbf{Real-time speech generation.} Per-request RTF is end-to-end latency divided by generated-audio duration; RTF-qualified goodput counts requests/s with RTF $\leq 1$ (Figs.~\ref{fig:serving_rtf} and~\ref{fig:serving_throughput}). OmniCXL maintains mean RTF below unity through concurrency 50 (0.901 versus 1.565 for RDMA). At concurrency 60, its mean RTF is 1.018 versus 1.755 for RDMA and 1.221 for DRAM (42.0\% below RDMA). Its qualified goodput reaches 0.939 versus 0.044 requests/s for RDMA (21.5$\times$), with 108 versus 10 of the 300 requests meeting RTF $\leq 1$.

\noindent\textbf{Disaggregated versus co-located serving.} The DRAM configuration provides a reference for local shared-memory communication, whereas OmniCXL enables inter-stage transfers across independently deployed GPU hosts. Although co-location avoids cross-host communication, disaggregated execution allows stages with different computational and memory requirements to be provisioned and scaled independently. At concurrency 60, OmniCXL achieves 2.608 requests/s compared with 2.366 requests/s for the co-located DRAM configuration, while reducing mean first-audio and end-to-end latency. These results demonstrate that CXL-based communication can sustain competitive application-level performance in a disaggregated multimodal pipeline, making independent stage placement a practical deployment option.

The comparison measures the integrated design; the payload trace independently motivates its two-class allocation.

\section{Related Work and Positioning}
\textbf{CXL communication.} HydraRPC develops CXL-oriented RPC~\cite{hydrarpc}; cMPI supports one-sided and two-sided communication over shared CXL memory~\cite{cmpi}; and CXL-CCL targets inter-node GPU collectives~\cite{cxlccl}. MemChannel studies switched-CXL traffic management~\cite{memchannel}, while eRPC, FaRM, HERD, and FaSST establish low-latency RPC and remote-memory designs~\cite{erpc,farm,herd,fasst}. OmniCXL focuses on a distinct communication unit: \emph{request-identified intermediate chunks} with independent consumption and reuse. Its specialization to a single producer--consumer pair per stage boundary enables compact, single-writer metadata while maintaining the keyed semantics demanded by concurrent multimodal requests.

\textbf{CXL memory systems.} Tigon and Pasha develop database architectures for CXL pods~\cite{tigon,pasha}, while cxlalloc and CtXnL address shared allocation and transactional coherence~\cite{cxlalloc,ctxnl}. Oasis and Octopus explore CXL resource and memory-pool organization~\cite{oasis,octopus}. Pond, M5, NeoMem, and Melody address pooled-memory management or characterization~\cite{pond,m5,neomem,melody}; TraCT leverages CXL for KV-cache sharing in disaggregated LLM inference~\cite{tract}. Disaggregated systems such as Infiniswap, AIFM, Clio, and LegoOS expose remote memory through paging, application integration, or dedicated memory nodes~\cite{infiniswap,aifm,clio,legoos}. OmniCXL instead optimizes the lifecycle of short-lived multimodal stage outputs. Combining size-based provisioning, per-cell acknowledgement, and private key discovery aligns shared-memory management with the observed mixture of rare large objects and frequent streaming chunks. The selected cell geometry follows the evaluated vLLM-Omni configuration, whereas the generation-based ownership mechanism applies across differently provisioned size classes. Unlike database-oriented coherence schemes~\cite{ctxnl,xtra}, per-route single-writer maps avoid cross-host updates to the same metadata word.

\section{Conclusion}
OmniCXL specializes CXL shared-memory communication for streaming multimodal inference through trace-guided cell sizing, single-writer generation maps, and independent request-keyed reclamation. Its 14,949-chunk characterization motivates two size classes that reduce provisioned cell capacity by 94.63\%. Across three H200-equipped hosts, OmniCXL improves throughput by 98.8\% and reduces mean first-audio and end-to-end latency by 37.6\% and 42.8\% at concurrency 60 versus default Mooncake RDMA. These results demonstrate the value of streaming-aware ownership and provisioning for disaggregated multimodal serving.


\clearpage
\IEEEtriggeratref{25}

\end{document}